\documentclass[final,5p,times,twocolumn]{elsarticle}
\usepackage[T1]{fontenc}
\usepackage{amsmath,amssymb,amsthm,booktabs}
\usepackage{microtype}
\usepackage{tikz}

\usepackage{flushend}
\usepackage{hyperref}
\usepackage{xspace}
\biboptions{sort&compress}
\journal{Information Processing Letters}
\hypersetup{
  pdftitle={The Exact 33/32-Approximation Threshold for Bipartite Sum Coloring},
  pdfauthor={Krzysztof Turowski, Michał Małafiejski, Krzysztof Giaro},
  hidelinks,bookmarksnumbered=true
}
\newtheorem{theorem}{Theorem}
\newtheorem{lemma}{Lemma}
\newtheorem{corollary}{Corollary}
\newcommand{\cost}{\operatorname{cost}}
\newcommand{\Exp}{\mathbb{E}}
\newcommand{\clip}[1]{\left[#1\right]_0^1}
\newcommand{\pos}[1]{\left[#1\right]_+}
\newcommand{\NPClass}{\textnormal{\sffamily NP}\xspace}
\newcommand{\PClass}{\textnormal{\sffamily P}\xspace}

\begin{document}
\begin{frontmatter}

\title{The Exact $\frac{33}{32}$-Approximation Threshold for Bipartite Sum Coloring}

\author[uj]{Krzysztof Turowski\corref{cor1}}
\ead{krzysztof.szymon.turowski@gmail.com}

\author[pg]{Michał Małafiejski}
\author[pg]{Krzysztof Giaro}

\cortext[cor1]{Corresponding author.}

\affiliation[uj]{
  organization={Theoretical Computer Science Department,
                Jagiellonian University},
  addressline={Łojasiewicza 6},
  city={Kraków},
  postcode={30-348},
  country={Poland}
}

\affiliation[pg]{
  organization={Department of Algorithms and Systems Modelling,
                Faculty of Electronics, Telecommunications and Informatics,
                Gdańsk University of Technology},
  addressline={Narutowicza 11/12},
  city={Gdańsk},
  postcode={80-233},
  country={Poland}
}

\begin{abstract}
We settle the approximability of minimum sum coloring on bipartite graphs.
A deterministic strongly polynomial algorithm achieves a ratio of $33/32$,
and achieving any smaller fixed ratio is \NPClass-hard. The algorithm rounds a
fractional $4$-pseudocoloring and uses at most five colors. The integrality
gap of this relaxation with respect to the chromatic sum is exactly
$33/32$. The same
approximation threshold holds for arbitrary positive rational vertex
weights. We also show
that restricting the palette to $k\ge2$ colors incurs a tight worst-case
factor of $3^{k-1}/(3^{k-1}-1)$. Thus five colors are necessary
to improve on the previous bound of $27/26$.
\end{abstract}

\end{frontmatter}

\section{Introduction}\label{sec:introduction}

Let $G=(V,E)$ be a finite simple graph. A proper coloring of $G$ is a
mapping $c\colon V\to\{1,2,\ldots\}$ such that $c(u)\ne c(v)$ for every
$uv\in E$. Following Kubicka and Schwenk~\cite{KubickaSchwenk1989}, we
define the \emph{chromatic sum} of $G$ by
\[
  \Sigma(G)=\min_c \cost(c),\qquad \cost(c)=\sum_{v\in V}c(v),
\]
where the minimum is taken over all proper colorings of $G$.
The \emph{minimum sum coloring problem} consists in finding a coloring
attaining this minimum.

Consider a set of unit-time jobs available at time zero. Suppose that any
number of jobs can be executed in one time slot, provided that no two of
them are in conflict. If the edges of $G$ represent the conflicts, then
$c(v)$ is the completion time of job $v$ and $\Sigma(G)$ is the minimum
total completion time~\cite{BarNoyEtAl1998}. A bipartite conflict graph
allows us to finish all jobs in two slots. A third slot may nevertheless
reduce the total completion time.
In the example of Kubicka and Schwenk~\cite[Fig.~1]{KubickaSchwenk1989},
three leaves are attached to each end of a single edge. Each part of
the resulting tree has four vertices, so a two-coloring costs at least
$12$. Scheduling all six leaves first and the two remaining vertices
one after the other gives a sum of $11$.

A minimum sum coloring of a tree can be found in linear
time~\cite{KubickaSchwenk1989}.
For bipartite graphs of maximum degree at most three,
Ma{\l}afiejski et al.~\cite{Giaro2002,Malafiejski2004}
gave a quadratic-time algorithm. They also proved \NPClass-completeness of
the decision problem $\Sigma(G)\le K$ for planar bipartite graphs of
maximum degree at most five. Kosowski~\cite{Kosowski2009} settled the
case of maximum degree four by giving a quadratic-time algorithm for
computing $\Sigma(G)$. A different way to restrict the problem is to
bound the excess of the sum over the order of the graph.
Recently, Mishra et al.~\cite{Mishra2026} showed that on an arbitrary
$n$-vertex graph one can decide whether $\Sigma(G)\le n+k$ in time
$2^k n^{O(1)}$.

For arbitrary bipartite graphs, Bar-Noy et al.~\cite{BarNoyEtAl1998}
gave a $9/8$-approximation algorithm. Bar-Noy and Kortsarz~\cite{BarNoyKortsarz1998}
improved the ratio to $10/9$ and showed that a polynomial-time
approximation scheme would imply $\PClass=\NPClass$. Ma{\l}afiejski et
al.~\cite{Giaro2002,Malafiejski2004} improved the ratio to $27/26$.
Their algorithm finds two disjoint independent sets $C_1,C_2$ maximizing
$2|C_1|+|C_2|$. It keeps none, one or both of these classes and colors
the remaining vertices according to the bipartition. The best of the
three colorings uses at most four colors. For a comparison of the
approximation ratios on bipartite, interval, chordal and other classes
of graphs see DeHaan and Friggstad~\cite[Table~1]{DeHaan2023}.
Asratian and Kuzyurin~\cite{Asratian2015} obtained a $(1+\varepsilon)$-approximation
for each fixed $\varepsilon>0$ with polynomial \emph{average} running
time under their distribution on bipartite graphs.

Ma{\l}afiejski et al.~\cite{Giaro2002,Malafiejski2004} asked how close
$1/26$ is to the least $\varepsilon$ for which a polynomial-time
$(1+\varepsilon)$-approximation algorithm exists. We show that this
minimum is $1/32$, unless $\PClass=\NPClass$. Our algorithm rounds a fractional
$4$-pseudocoloring to obtain a proper coloring with at most five colors.
The fifth color is necessary to improve on $27/26$, even if we place
no restriction on the running time.

Our hardness construction also shows that the rounding bound is tight.
On the bipartite graphs obtained by applying the construction to
complete graphs of increasing order, the ratio of the chromatic sum
to the minimum cost of a fractional $4$-pseudocoloring tends to
$33/32$. Thus the integrality gap is exactly $33/32$
(Corollary~\ref{cor:gap}).

Pikies and Kubale~\cite{PikiesKubale2020} extended the $27/26$ guarantee
to bipartite graphs with positive integer vertex weights. We show
that the $33/32$ approximation threshold holds for arbitrary positive
rational vertex weights. This follows from the
vertex-wise guarantee of our rounding procedure and the weighted
structure underlying our hardness construction.

In Section~\ref{sec:palette} we use pseudocolorings to determine the
cost of bounding the number of colors. In Section~\ref{sec:hardness}
we combine a reduction from maximum independent set with the density
gap of~\cite[Theorem~1.1]{OpenAI2026VertexCover} to obtain the lower
bound of $33/32$. In Section~\ref{sec:algorithm} we give the matching
approximation algorithm. Section~\ref{sec:weighted} extends both
bounds to weighted sum coloring. We conclude with two open problems
in Section~\ref{sec:conclusions}.

\section{Pseudocolorings and the number of colors}\label{sec:palette}

Let $G=(L\cup R,E)$ be bipartite. For $k\ge 2$ let $\Sigma_k(G)$ be the
minimum sum of a proper coloring of $G$ with colors in $\{1,\ldots,k\}$.
We compare $\Sigma_k(G)$ with the unrestricted optimum $\Sigma(G)$.
For $h\ge 1$ an \emph{$h$-pseudocoloring} assigns labels from
$\{1,\ldots,h\}$ to the vertices, with the first $h-1$ classes
independent~\cite{Giaro2002,Malafiejski2004,PikiesKubale2020}. Denote its minimum cost by $P_h(G)$.
Replacing each color $i$ by $\min\{i,h\}$ gives $P_h(G)\le\Sigma(G)$.

\begin{theorem}\label{thm:palette}
For each integer $k\ge 2$,
\[
  \sup_G\frac{\Sigma_k(G)}{\Sigma(G)}
      =\frac{3^{k-1}}{3^{k-1}-1},
\]
where $G$ ranges over all nonempty bipartite graphs.
\end{theorem}

\begin{proof}
Put $h=k-1$. Given an $h$-pseudocoloring $q$, let
$N_i=|\{v:q(v)\ge i\}|$ and $S_i=\sum_{j=1}^i N_j$, with $S_0=0$.
For each $1\le i\le h$, keep the classes of labels smaller than $i$
and use colors $i,i+1$ on the two parts of the remaining graph, giving
the smaller color to the larger part. If $A$ is the least cost obtained,
then
\[
  A\le S_{i-1}+\tfrac32 N_i=\tfrac12(3S_i-S_{i-1}).
\]
Indeed, $S_{i-1}$ already counts $i-1$ for each remaining vertex.
It follows by induction that $S_i\ge(1-3^{-i})A$. Since
$S_h=\cost(q)$, applying this to a minimum pseudocoloring gives
\begin{equation}\label{eq:completion}
  \Sigma_k(G)\le A\le\frac{3^h}{3^h-1}P_h(G)
                     \le\frac{3^h}{3^h-1}\Sigma(G).
\end{equation}

For the reverse inequality we modify the construction
with corresponding independent sets from~\cite[Section~3.2]{BarNoyEtAl1998}.
Fix an integer $r\ge 1$ and put $T_i=3^{h-i}r$ for $1\le i\le h$
and $T_{h+1}=0$.

On each side of the bipartition take $h$ sets of sizes
$T_i-T_{i+1}$, $1\le i\le h$, and one additional vertex. Join all
pairs of vertices on opposite sides except those in corresponding sets.
The two additional vertices are adjacent to all vertices on the opposite
side. Giving color $i$ to both sets of index $i$ and colors $k,k+1$ to
the additional vertices costs
\[
    2\sum_{i=1}^{h}T_i+2k+1=(3^h-1)r+2k+1.
\]

Now consider any proper coloring with colors at most $k$. A color
occurring on both sides is confined to a single pair of corresponding
sets. The colors of the two additional vertices are distinct and each
occurs on only one side. Hence the first color $i$ absent from at least
one side satisfies $i\le k-1$. For $1\le j\le i$, the first $j-1$
colors meet at most $j-1$ pairs of sets. As the set sizes are
nonincreasing, at least $T_j$ vertices in the sets on each side have
color at least $j$. On the side missing $i$, at least $T_i$ of them
have color at least $i+1$. Thus the sets alone contribute at least
\[
     2\sum_{j=1}^i T_j+T_i=3T_1=3^h r.
\]
The two additional vertices contribute at least three, and the
bipartition attains $3^h r+3$. Letting $r$ tend to infinity proves
the assertion.
\end{proof}

The first few values in Theorem~\ref{thm:palette} are
\[
\setlength{\arraycolsep}{3pt}
\begin{array}{c|cccccc}
 k & 2 & 3 & 4 & 5 & 6 & \cdots \\ \hline
 \sup_G\,\Sigma_k(G)/\Sigma(G)
   & 3/2 & 9/8 & 27/26 & 81/80 & 243/242 & \cdots
\end{array}
\]
For $k=2,3,4$ the corresponding approximation ratios can be attained in
polynomial time by~\eqref{eq:completion}. Indeed, $P_1(G)=|V|$. A minimum
$2$-pseudocoloring can be found by computing a maximum independent set
and a minimum $3$-pseudocoloring by computing a minimum
cut~\cite{Giaro2002,Malafiejski2004}.

By~\eqref{eq:completion}, a minimum $4$-pseudocoloring would yield
a five-coloring of cost at most $(81/80)\Sigma(G)$. More generally,
the factor $3^h/(3^h-1)$ tends to one as $h$ increases. Can we improve
on the ratio $27/26$ in polynomial time by finding a minimum
$h$-pseudocoloring for some fixed $h\ge4$?

\section{Hardness of approximation}\label{sec:hardness}

Let $G$ be a nonempty graph of order $n$ with independence number
$\alpha(G)$. We replace each vertex of $G$ by a bag of vertices
to obtain a bipartite graph $B(G)$ with chromatic sum
$132n-8\alpha(G)$ (Theorem~\ref{thm:reduction}).

\subsection{Construction}\label{sec:construction}

For each $v\in V(G)$ take a \emph{bag} $B_v$ with two parts $L_v,R_v$. Each part contains one vertex of each type
$(i,j)\in\{1,2,3\}^2\setminus\{(3,3)\}$. Its weight in
Table~\ref{tab:types} gives the number of copies in the unweighted
graph. On both sides, the two coordinates define the colorings
$a(i,j)=i$ and $b(i,j)=j$.
\begin{table}[ht]
\centering
\caption{Types, weights and colors on each side of a bag.}\label{tab:types}
\small
\setlength{\tabcolsep}{2.8pt}
\begin{tabular}{@{}lcccccccc@{}}
\toprule
Type & $(1,1)$ & $(2,2)$ & $(1,2)$ & $(1,3)$ & $(2,1)$ & $(3,1)$ & $(2,3)$ & $(3,2)$\\
\midrule
Weight & 24 & 8 & 2 & 3 & 2 & 1 & 2 & 2\\
$a$ & 1 & 2 & 1 & 1 & 2 & 3 & 2 & 3\\
$b$ & 1 & 2 & 2 & 3 & 1 & 1 & 3 & 2\\
\bottomrule
\end{tabular}
\end{table}

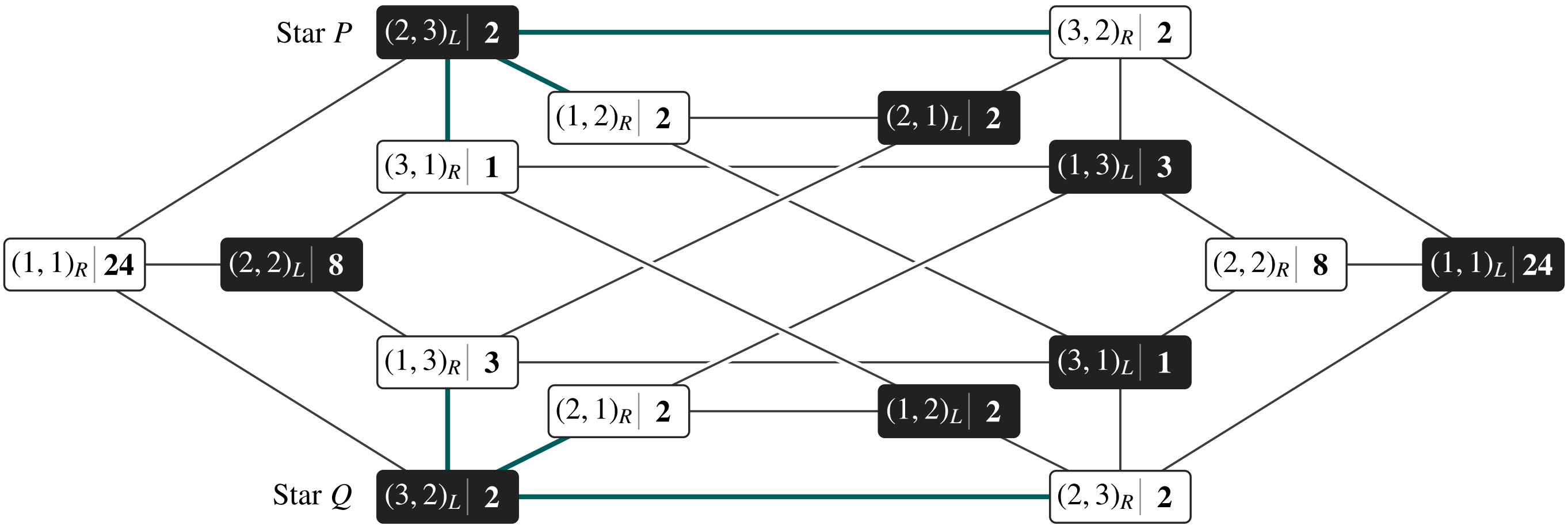
\begin{figure*}[t]
\centering
\begin{tikzpicture}[
  x=1pt,y=1pt,inner sep=0pt,
  ordinary/.style={draw=black!76,line width=.72pt},
  bridge/.style={ordinary,preaction={draw=white,line width=3.1pt}},
  star edge/.style={draw=teal!73!black,line width=1.6pt},
  partL/.style={fill=black!87,draw=black!87,text=white},
  partR/.style={fill=white,draw=black!85,text=black}]
  \def\bagvertices {
    L/2/3/2/-110/76, R/3/2/2/110/76,
    R/1/2/2/-54/48,  L/2/1/2/54/48,
    R/3/1/1/-110/32, L/1/3/3/110/32,
    R/1/1/24/-232/0, L/2/2/8/-161/0,
    R/2/2/8/161/0,   L/1/1/24/232/0,
    R/1/3/3/-110/-32,L/3/1/1/110/-32,
    R/2/1/2/-54/-48, L/1/2/2/54/-48,
    L/3/2/2/-110/-76,R/2/3/2/110/-76}
  \foreach \side/\i/\j/\w/\xx/\yy in \bagvertices
    \coordinate (\side\i\j) at (\xx,\yy);
  \foreach \a/\b in {
    23/11,22/11,32/11,11/32,11/22,11/23,
    22/31,22/13,13/22,31/22,13/32,21/32,12/23,31/23,
    21/12,12/21,13/31,31/13}
    \draw[ordinary] (L\a) -- (R\b);
  \foreach \a/\b in {31/12,13/21,21/13,12/31}
    \draw[bridge] (L\a) -- (R\b);
  \foreach \a/\b in {23/12,23/32,23/31,32/21,32/23,32/13}
    \draw[star edge] (L\a) -- (R\b);
  \foreach \side/\i/\j/\w/\xx/\yy in \bagvertices {
    \begin{scope}[shift={(\xx,\yy)}]
      \node[part\side,rounded corners=2pt,line width=.65pt,
            minimum width=46pt,minimum height=17pt]
            at (0,0) {};
      \node[part\side,draw=none,fill=none] at (-8,0) {$(\i,\j)_{\side}$};
      \draw[black!45,line width=.45pt] (6.5,-6) -- (6.5,6);
      \node[part\side,draw=none,fill=none,font=\bfseries] at (14.5,0) {\w};
    \end{scope}
  }
  \node[anchor=east] at (-141,76) {Star $P$};
  \node[anchor=east] at (-141,-76) {Star $Q$};
\end{tikzpicture}
\caption{One weighted bag $B_v$. Each vertex shows its type $(i,j)$, its side
$L$ or $R$ and, after the vertical bar, its weight.
The thick edges form the two disjoint stars $P$ and $Q$ used in the proof
of Lemma~\ref{lem:incompatibility}. Edges to other bags are given by~\eqref{eq:cross}.
The authors used ChatGPT to help write the TikZ code.}
\label{fig:gadget}
\end{figure*}

All edges join opposite sides. Within a bag, join $(i,j)$ to $(i',j')$
if and only if $i\ne i'$ and $j\ne j'$
(Figure~\ref{fig:gadget}). For each edge $uv$ of $G$, add two
matchings of six edges each, one between $L_u$ and $R_v$ and the
other between $L_v$ and $R_u$. In each matching, join the following
pairs of types in both orders.
\begin{equation}\label{eq:cross}
     (1,2)\leftrightarrow(1,3),\quad
     (2,1)\leftrightarrow(2,3),\quad
     (3,1)\leftrightarrow(3,2).
\end{equation}
There are no other edges.
Denote the resulting weighted graph by $\widehat B(G)$.
To obtain $B(G)$ replace each vertex of weight $w$ by $w$ pairwise
nonadjacent copies and each edge by all edges between the two
corresponding sets. The total weight on each side of a bag is $44$.
Copies of a vertex have identical neighborhoods, so giving them
their least color preserves properness and cannot increase any
bag's cost. Conversely, every coloring of $\widehat B(G)$ extends
to the copies at the same cost.

Both $a$ and $b$ are proper within a bag and have costs $124$ and $132$,
respectively. For each pair in~\eqref{eq:cross} the first coordinates
coincide and the two second coordinates are the other two elements of
$\{1,2,3\}$. Hence adjacent bags may use any combination of $a$ and $b$
except $(a,a)$. For an independent set $I$ in $G$ use $a$ in $B_v$ if
$v\in I$ and $b$ otherwise. This gives a three-coloring of cost
\begin{equation}\label{eq:independent}
     124|I|+132(n-|I|)=132n-8|I|.
\end{equation}
To prove the matching lower bound we show that the vertices
whose bags cost less than $132$ form an independent set in $G$.

\subsection{Colorings of a bag}

Call a bag \emph{cheap} if its cost is less than $132$. Write
$(i,j)_D$ for the vertex of type $(i,j)$ on side $D\in\{L,R\}$.
Let $H$ and $O$ be the sets of diagonal and off-diagonal vertices
of a bag, respectively. Partition the off-diagonal types into
\[
   X=\{(1,2),(1,3)\},\quad Y=\{(2,1),(3,1)\},\quad Z=\{(2,3),(3,2)\}.
\]
On each side $D$, the sets $X_D,Y_D,Z_D$ have weights $5,3,4$,
respectively. For any set $S$ of vertices in a bag, write
$w(S)=\sum_{x\in S}w(x)$ and $C(S)=\sum_{x\in S}w(x)c(x)$
for its weight and cost.

\begin{lemma}\label{lem:local}
Every properly colored weighted bag costs at least $124$.
In a cheap bag both vertices of type
$(1,1)$ have color $1$, both of type $(2,2)$ have color $2$, and
all vertices of $X_L$ or all vertices of $X_R$ have color $1$.
\end{lemma}

\begin{proof}
It suffices to consider a cheap bag. For $i=1,2$ let $m_i$ be
the total weight of vertices of color $i$ in $O$.

\emph{Forcing color $1$.}
An independent set in $O$ meets at most one side of each of the
complete bipartite graphs induced by $X_L\cup Y_R$ and $X_R\cup Y_L$.
Its weight in each is at most $5$, and at most $3$ unless it
contains both $X$ vertices. In $Z_L\cup Z_R$ the edges
$(2,3)_L\text{--}(3,2)_R$ and $(3,2)_L\text{--}(2,3)_R$
limit its weight to $4$. If the set contains $X_L\cup X_R$,
it has weight $10$ since every other vertex in $O$ has a
neighbor there. Otherwise its weight is at most $5+3+4=12$.
Hence $m_1,m_2\le12$.

Let $W$ be the weight of color $1$ in the whole bag. Since
\[
  W+2(88-W)\le C(H)+C(O)<132,
\]
we have $W>44$. If neither vertex of type $(1,1)$ has color $1$,
at most $16$ of this weight lies in $H$. If exactly one does,
it excludes the opposite vertex of type $(2,2)$, leaving at most
$24+8=32$ in $H$. Either way $W\le32+m_1\le44$, a contradiction.
Thus both vertices of type $(1,1)$ have color $1$, excluding it
from type $(2,2)$ and from $Z_L\cup Z_R$.

\emph{Forcing color $2$.}
We have $C(H)\ge 2\cdot24+2\cdot8\cdot2=80$. Since $w(O)=24$,
\[
  C(O)\ge m_1+2m_2+3(24-m_1-m_2)=72-2m_1-m_2.
\]
Let $k$ count the sets among $X_L,X_R$ entirely colored $1$.
The two complete bipartite graphs give $m_1\le5k+3(2-k)$.
For $k=2$, only the $Y$ and $Z$ vertices in $O$ can have
color $2$. The edges $(2,1)_L\text{--}(3,2)_R$,
$(3,1)_L\text{--}(2,3)_R$ and their left--right reversals
partition these vertices into four pairs. At most one vertex
per pair has color $2$, and each weighs at most $2$, so $m_2\le8$.
Thus
\[
\begin{array}{c|ccc}
 k &0&1&2\\ \hline
 \text{upper bound on }m_1&6&8&10\\
 \text{upper bound on }m_2&12&12&8\\
 \text{lower bound on }C(O)&48&44&44
\end{array}
\]
Hence the bag costs at least $80+44=124$. A color of at least $3$ on either
vertex of type $(2,2)$ would raise this bound by at least $8$,
contradicting cheapness. Both therefore have color $2$.

\emph{Color $1$ on $X$.}
Adjacency to type $(2,2)$ now excludes color $2$ from types
$(1,3)$ and $(3,1)$. Only types $(1,2),(2,1),(2,3)$ and $(3,2)$
in $O$ can still receive color $2$.
The edges $(1,2)_L\text{--}(2,3)_R$,
$(2,1)_L\text{--}(3,2)_R$ and their reversals pair these vertices,
so $m_2\le4\cdot2=8$ for every $k$.
If $k=0$, then $m_1\le6$ and $C(O)\ge72-2\cdot6-8=52$.
The bag would cost at least $80+52=132$. Thus $k\ge1$.
\end{proof}

\begin{lemma}\label{lem:incompatibility}
In a proper coloring of $B(G)$ no two adjacent vertices of $G$ have
cheap bags.
\end{lemma}

\begin{proof}
Suppose $uv\in E(G)$ and both $B_u,B_v$ are cheap.
As in Section~\ref{sec:construction}, give all copies of each vertex
their least color. This preserves properness and keeps both bags
cheap, so we may work in $\widehat B(G)$. For $s\in\{u,v\}$ write
$c_{s,D}(i,j)$ for the color of $(i,j)_D$ in $B_s$.

\emph{Aligning the sides.}
By Lemma~\ref{lem:local}, after interchanging the names of the two
parts globally if necessary, all of $X_L$ in $B_u$ has color $1$.
The edges $(1,2)\leftrightarrow(1,3)$ in~\eqref{eq:cross}
exclude color $1$ from both vertices of $X_R$ in $B_v$.
Hence Lemma~\ref{lem:local} forces all of $X_L$ in $B_v$
to have color $1$. The same edges now exclude color $1$ from
$X_R$ in $B_u$. In each bag $Y_R$ is complete to $X_L$, and
each vertex of $Z_R$ is adjacent to $(1,1)_L$. Thus every
off-diagonal vertex on the right has color at least $2$.
Moreover, $(1,3)_R$ and $(3,1)_R$ are adjacent to $(2,2)_L$,
so their colors are at least $3$.

\emph{Counting one bag.}
Fix $s\in\{u,v\}$ and count only vertices of $B_s$. By
Lemma~\ref{lem:local}, $C(H)=80$, and $C(X_L\cup Y_L)\ge5+3=8$.
The remaining eight vertices induce the two disjoint stars $P,Q$
in Figure~\ref{fig:gadget}. The table lists their leaves and the
corresponding weights in the same order.
\[
\setlength{\arraycolsep}{2.6pt}
\begin{array}{c|c|ccc|c}
 &\text{center}&\multicolumn{3}{c|}{\text{right leaves}}&
 \text{leaf weights}\\ \hline
 P&(2,3)_L&(1,2)_R&(3,2)_R&(3,1)_R&(2,2,1)\\
 Q&(3,2)_L&(2,1)_R&(2,3)_R&(1,3)_R&(2,2,3)
\end{array}
\]
Both centers weigh $2$ and are adjacent to $(1,1)_R$, so their
colors $p_s=c_{s,L}(2,3)$ and $q_s=c_{s,L}(3,2)$ are at least $2$.

Let $t$ be the color of a center and $d$ the weight of its last
leaf. The first two leaves have combined weight $4$.
The three leaf colors are at least $2,2,3$, respectively.
If $t=2$, the first two leaves must have color at least $3$.
If $t=3$, the last leaf must have color at least $4$. Adding the
cost of the center to the cost of the leaves gives
\[
\setlength{\arraycolsep}{3pt}
\begin{array}{c|c|c|c}
 t & \text{lower bound on cost} & P\ (d=1)&Q\ (d=3)\\ \hline
 2 & 2\cdot2+4\cdot3+3d &19&\mathbf{25}\\
 3 & 2\cdot3+4\cdot2+4d &\mathbf{18}&26\\
 4 & 2\cdot4+4\cdot2+3d &19&\mathbf{25}\\
 \ge5 & 2\cdot5+4\cdot2+3d &21&27
\end{array}
\]
The four sets partition $B_s$, so
\[
\begin{aligned}
 C(B_s)&=C(H)+C(X_L\cup Y_L)+C(P)+C(Q)\\
       &\ge 80+8+18+25=131.
\end{aligned}
\]
Since $C(B_s)$ is an integer less than $132$, each term attains
its lower bound. Thus $p_s=3$, and the last leaf $(3,1)_R$ of
$P$ has color $4$. In $Q$ we have $q_s\in\{2,4\}$.
If $q_s=2$, its first leaf $(2,1)_R$ has color $3$.
These conclusions hold separately in both bags.

\emph{The conflicting edge.}
If $q_u=2$, then $(2,1)_R$ in $B_u$ and $(2,3)_L$ in $B_v$
have the same color, since
\[
 c_{u,R}(2,1)=3=p_v=c_{v,L}(2,3).
\]
If $q_u=4$, then $(3,2)_L$ in $B_u$ and $(3,1)_R$ in $B_v$
have the same color, since
\[
 c_{u,L}(3,2)=4=c_{v,R}(3,1).
\]
Both pairs are cross-edges by~\eqref{eq:cross}, contradicting properness.
\end{proof}

Our supplementary Python program verifies Lemma~\ref{lem:local} by exhaustive
enumeration and tests all $371^2=137\,641$ ordered pairs of cheap
weighted bag colorings for compatibility across the twelve cross-edges,
confirming Lemma~\ref{lem:incompatibility}.

\begin{theorem}\label{thm:reduction}
Given a nonempty graph $G$ of order $n$, one can construct in
$O(n+|E(G)|)$ time a bipartite graph $B(G)$ of order $88n$ such that
\[
   \Sigma(B(G))=132n-8\alpha(G).
\]
\end{theorem}

\begin{proof}
By Lemma~\ref{lem:incompatibility} at most $\alpha(G)$ bags cost
less than $132$, and by Lemma~\ref{lem:local} each of them saves at
most eight. Hence $\Sigma(B(G))\ge132n-8\alpha(G)$. Taking a maximum
independent set in~\eqref{eq:independent} gives equality.
The construction uses a constant number of operations per vertex
and edge of $G$.
\end{proof}

\subsection{The lower bound on the approximation ratio}

\begin{theorem}\label{thm:hardness}
For every fixed $1\le\rho<33/32$, finding a $\rho$-approximate
minimum sum coloring is \NPClass-hard on bipartite graphs.
\end{theorem}

\begin{proof}
By the density gap in~\cite[Theorem~1.1]{OpenAI2026VertexCover},
for each fixed integer $q\ge4$ there is a deterministic polynomial-time
reduction from \textsc{3-Sat} to graphs $G$ of order $n$ such that
\[
 \begin{array}{ll}
 \alpha(G)>(1/2-1/q)n &\text{if the formula is satisfiable},\\
 \alpha(G)<n/q &\text{otherwise}.
 \end{array}
\]
Here we used $\alpha(G)=n-\tau(G)$, where $\tau(G)$ denotes the
minimum size of a vertex cover. Choose $q$ so large that
\mbox{$\rho(128+8/q)<132-8/q$}. This is possible since $132/128=33/32$. By Theorem~\ref{thm:reduction}
a $\rho$-approximation on $B(G)$ returns a coloring of cost below
$(132-8/q)n$ in the first case, whereas every proper coloring costs
more than this in the second case.
\end{proof}

\section{Rounding fractional pseudocolorings}\label{sec:algorithm}

The algorithm of Ma{\l}afiejski et al.~\cite{Giaro2002,Malafiejski2004} starts
with a minimum $3$-pseudocoloring. We extend this approach by allowing
fractional assignments to the first three independent sets. Rounding
a minimum fractional $4$-pseudocoloring gives a $33/32$-approximation,
matching the lower bound of Theorem~\ref{thm:hardness}.

\subsection{The linear programming relaxation}\label{sec:fractional}

Let $G=(L\cup R,E)$ be bipartite, $n=|V(G)|$ and $m=|E|$.
For $h\ge1$ let $F_h(G)$ be the optimum of the following linear
programming relaxation of $P_h(G)$. We call a feasible solution a
\emph{fractional $h$-pseudocoloring}. Here $x_{vi}$ is the fraction of vertex $v$ assigned label $i$, and the
remaining fraction $1-\sum_{i=1}^{h-1}x_{vi}$ receives label $h$.
\begin{equation}\label{eq:lp}
\begin{aligned}
 &\text{minimize}\quad
   \sum_{v\in V(G)}\left(h-\sum_{i=1}^{h-1}(h-i)x_{vi}\right)\\
 &\text{subject to}\\[-.5ex]
 &\quad\begin{alignedat}{2}
    \sum_{i=1}^{h-1}x_{vi}&\le1 &\quad &(v\in V(G)),\\
    x_{ui}+x_{vi}&\le1 &&(uv\in E,\ 1\le i<h),\\
    x_{vi}&\ge0 &&(v\in V(G),\ 1\le i<h).
  \end{alignedat}
\end{aligned}
\end{equation}
The integral solutions are precisely the $h$-pseudocolorings. Moreover,
merging the last two labels of a fractional $(h+1)$-pseudocoloring
gives a fractional $h$-pseudocoloring of no greater cost. Hence
\[
       F_h(G)\le P_h(G)\le\Sigma(G),\qquad F_h(G)\le F_{h+1}(G).
\]

For $h=3$ the relaxation is exact. To see this, take an optimal solution
and draw $U$ uniformly from $(0,1)$. On $L$ assign label one if
$x_{v1}>U$ and label two if $x_{v2}>1-U$. On $R$ interchange $U$ and
$1-U$. Give the remaining vertices label three. The edge constraints
ensure that the first two classes are independent. Since
$x_{v1}+x_{v2}\le1$, the two tests at a vertex are disjoint. Thus its
expected label is $3-2x_{v1}-x_{v2}$. Summing over the vertices gives
$P_3(G)\le F_3(G)$, whence $F_3(G)=P_3(G)$.

For $h=4$ the objective in~\eqref{eq:lp} is
$\sum_{v\in V(G)}(4-3x_{v1}-2x_{v2}-x_{v3})$. The program has $3n$
variables and $n+3m$ inequalities besides nonnegativity. We now show
how to round a solution even when the three tests at a vertex overlap.

\subsection{Rounding to a proper coloring with at most five colors}

Order the two parts of $G$ uniformly at random, calling them $A$ and $B$.
For a fractional $4$-pseudocoloring and thresholds $t_1,t_2,t_3$ let
\[
   C_i=\{v\in A:x_{vi}>t_i\}\cup\{v\in B:x_{vi}>1-t_i\}.
\]
Each $C_i$ is independent, since otherwise the two endpoints of an edge
would have $x_{ui}+x_{vi}>1$. Assign to $v$ the least $i$ for which
$v\in C_i$. Assign the remaining vertices of $A$ color four and those
of $B$ color five. This is a proper coloring even when the sets $C_i$
overlap.

Draw $U$ uniformly from $(0,1)$ and choose a row of
Table~\ref{tab:rules} with probability $w/16$. The ordering, the row
and $U$ are mutually independent. We use the same row and the same
$U$ for all vertices.
The constants $-1$ and $2$ select the whole of $A$ and $B$, respectively.
In the last five rows $C_3=B$, so the fifth color is unnecessary in
these rows. Only the third row tests all three fractional coordinates.

\begin{table}[ht]
\centering
\caption{The distribution of the thresholds.}\label{tab:rules}
\begin{tabular}{@{}ccccc@{}}
\toprule
Row & $w$ & $t_1$ & $t_2$ & $t_3$\\
\midrule
1 & 1 & $-1$ & $2$ & $2$\\
2 & 3 & $U/4$ & $2$ & $-1$\\
3 & 3 & $U/2$ & $1-U/2$ & $1-U/2$\\
4 & 1 & $U$ & $(1-U)/2$ & $2$\\
5 & 1 & $U$ & $1-U$ & $2$\\
6 & 2 & $(1+U)/4$ & $(3-2U)/4$ & $2$\\
7 & 3 & $(1+U)/2$ & $(1-U)/4$ & $2$\\
8 & 2 & $(1+U)/2$ & $(1-U)/2$ & $2$\\
\bottomrule
\end{tabular}
\end{table}

\begin{lemma}\label{lem:round}
For each vertex $v\in V(G)$ the expected color satisfies
\[
      \Exp[c(v)]\le \frac{33}{32}(4-3x_{v1}-2x_{v2}-x_{v3}).
\]
\end{lemma}

\begin{proof}
Fix $v$ and put $\mathbf{x}_v=(x,y,z)=(x_{v1},x_{v2},x_{v3})$.
Let $M(x,y,z)$ be the expected color obtained by applying the tests
at a single vertex for any nonnegative triple with $x+y+z\le1$.
It suffices to prove the inequality on the triangle $x+y+z=1$.
Indeed, put $\delta=1-x-y-z$ and $\mathbf{x}'_v=(x,y,z+\delta)$.
We compare the two triples only at $v$, using the same random choices.
The modified triple need not extend to a feasible LP solution.
Only row~3 can change the color.
On either side the third threshold is uniform on an interval of
length $1/2$, so the probability that the third test changes is at most $2\delta$.
If the color changes, it falls from four or five to three, saving
at most two. Hence
\[
 M(\mathbf{x}_v)-M(\mathbf{x}'_v)
 \le\tfrac3{16}\cdot(2\delta)\cdot 2=\tfrac34\delta,
\]
whereas the right-hand side decreases by $33\delta/32$.
Since $3/4<33/32$, the bound at $\mathbf{x}'_v$ implies the bound
at $\mathbf{x}_v$.

Fix a row $r$ and a side $D\in\{A,B\}$. Write $Q_j^D$ for the
length of the set of $U\in(0,1)$ for which $v$ misses
$C_1,\ldots,C_j$. Missing all three tests gives color four on $A$
and five on $B$. Summing the tail probabilities gives the
conditional mean
\begin{equation}\label{eq:tails}
    m_D=1+Q_1^D+Q_2^D+d_D Q_3^D,\qquad d_A=1,\quad d_B=2.
\end{equation}
Set $S_r=(m_A+m_B)_r$. Each side has probability $1/2$ and row
$r$ has probability $w_r/16$, so
\[
       32M(\mathbf{x}_v)=\sum_{r=1}^8 w_r S_r.
\]

Cut the triangle by the lines on which one coordinate is
$1/4,1/2$ or $3/4$, and by $y=z$ (Figure~\ref{fig:triangle}).
We claim that $M(\mathbf{x}_v)$ is convex on each resulting cell.

To see why the last cut is needed, consider row~3. The second and
third thresholds coincide on each side. Missing both tests means
that $\max\{y,z\}$ is at most their common threshold. On each side
of the line $y=z$ this maximum is a fixed coordinate. Thus in
computing any $Q_j^D$ we have at most one increasing and one
decreasing threshold in $U$. A constant test either excludes the
whole interval or imposes no restriction.

More explicitly, let $s(U)=a+bU$ denote the threshold on the chosen
side, i.e., $t_i(U)$ on $A$ and $1-t_i(U)$ on $B$. Missing the test
for a coordinate $u$ means $u\le s(U)$. For $b>0$ this gives a lower
endpoint $\clip{(u-a)/b}$, and for $b<0$ it gives an upper endpoint
of the same form, where $\clip{t}=\min\{1,\max\{0,t\}\}$.
Use $0$ or $1$ for an absent lower or upper endpoint. All the
values $s(0),s(1)$ of nonconstant tests are multiples of $1/4$.
Consequently the two clipped endpoints $\ell,h$ are affine on each
cell. For example, in row~3 on side $A$,
\[
 Q_3^A=\pos{\clip{2-2\max\{y,z\}}-\clip{2x}},
 \qquad \pos{t}=\max\{0,t\}.
\]
The length $\pos{h-\ell}$ is convex even if the endpoints exchange
order within a cell, so no further cuts are needed. The claim now
follows from~\eqref{eq:tails}.

\begin{figure}[t]
\centering
\begin{tikzpicture}[
  x={(44pt,0pt)},y={(22pt,38.10512pt)},
  every node/.style={font=\footnotesize,inner sep=0pt},
  vertex/.style={circle,draw=black,fill=white,minimum size=13pt,
                 line width=.55pt,font=\small},
  extra/.style={vertex,fill=black,text=white}]
  \foreach \k in {1,2,3}{
    \draw[black!55,line width=.45pt]
      (0,\k) -- (4-\k,\k)
      (\k,0) -- (\k,4-\k)
      (0,\k) -- (\k,0);
  }
  \draw[line width=.85pt] (0,0) -- (4,0) -- (0,4) -- cycle;
  \draw[line width=.8pt,dash pattern=on 3pt off 2pt]
    (0,0) -- (2.42,2.42) node[right=3pt] {$y=z$};
  \node[below=11pt] at (0,0) {$(1,0,0)$};
  \node[below=11pt] at (4,0) {$(0,1,0)$};
  \node[above=11pt] at (0,4) {$(0,0,1)$};
  \foreach \k/\val/\rev in {1/{1/4}/{3/4},2/{1/2}/{1/2},3/{3/4}/{1/4}}{
    \node[below=11pt] at (\k,0) {$y=\val$};
    \node[right=10pt] at (4-\k,\k) {$z=\val$};
    \node[left=10pt] at (0,\k) {$x=\rev$};
  }
  \foreach \u/\v/\slack in {
    0/0/0, 1/0/0, 2/0/0, 3/0/2, 4/0/0,
    0/1/1, 1/1/0, 2/1/2, 3/1/0,
    0/2/0, 1/2/3, 2/2/0,
    0/3/0, 1/3/3,
    0/4/0}{
    \node[vertex] at (\u,\v) {$\slack$};
  }
  \node[extra] at (.5,.5) {$1$};
  \node[extra] at (1.5,1.5) {$0$};
\end{tikzpicture}
\caption{The subdivision of $x+y+z=1$ for $x,y,z\ge0$.
Each circle gives the scaled slack $\Delta$ at that vertex.
The line $y=z$ adds the two black vertices
$(3/4,1/8,1/8)$ and $(1/4,3/8,3/8)$.
The authors used ChatGPT to help write the TikZ code.}
\label{fig:triangle}
\end{figure}
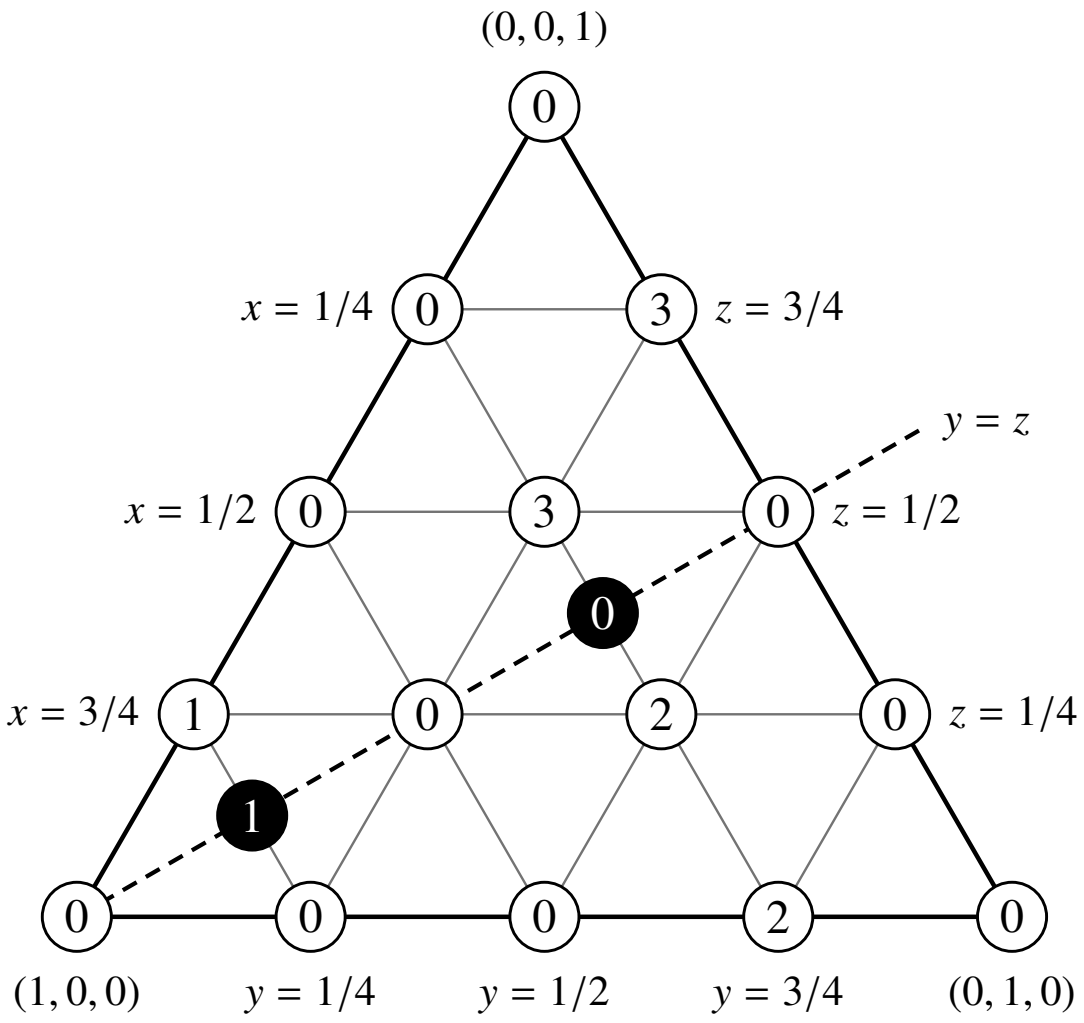

\begin{samepage}
The grid vertices are the fifteen triples $(i,j,k)/4$ with
$i,j,k$ nonnegative integers summing to four. On the line $y=z$
we have $y=z=(1-x)/2$. Only the cuts $x=1/4$ and $x=3/4$
give new vertices, $(1/4,3/8,3/8)$ and $(3/4,1/8,1/8)$.
Define the scaled slack
\[
 \Delta=64\bigl(\tfrac{33}{32}(4-3x-2y-z)-M(\mathbf{x}_v)\bigr).
\]
\end{samepage}
Table~\ref{tab:vertices-eval} in~\ref{app:rounding} gives all eight
contributions $S_r$ at each vertex. The resulting values of $\Delta$,
shown in Figure~\ref{fig:triangle}, are nonnegative. Every point of
a cell is a convex combination of its vertices. Since $\Delta$ is
concave on the cell, it is nonnegative throughout the triangle.
\end{proof}

\subsection{Derandomization and running time}\label{sec:sweep}

\begin{theorem}\label{thm:upper}
There is a deterministic strongly polynomial algorithm which, for every
bipartite graph $G$, finds a proper coloring $c$ using at most five
colors with
\[
     \cost(c)\le\tfrac{33}{32}F_4(G)\le\tfrac{33}{32}\Sigma(G).
\]
\end{theorem}

\begin{proof}
Solve~\eqref{eq:lp} for $h=4$. By Lemma~\ref{lem:round} and linearity
of expectation, $\Exp[\cost(c)]\le(33/32)F_4(G)$.
Fix an order and a row. A \emph{breakpoint} is a value $U\in(0,1)$
at which a nonconstant test satisfies $x_{vi}=t_i(U)$ for $v\in A$
or $x_{vi}=1-t_i(U)$ for $v\in B$. Each such test is affine in $U$
and has at most one breakpoint. Sort the breakpoints, adjoining
$0$ and $1$. The coloring is constant on every open interval between
successive distinct breakpoints. The endpoints have probability zero,
so the least cost over these intervals and choices of row and order
is at most the expected cost.

There are at most $3n$ breakpoints for each choice. During a sweep update
all tests changing at a common breakpoint together and recompute the
colors of just the affected vertices. Record the cheapest interval and
reconstruct its coloring at the midpoint. This takes $O(n\log n)$
arithmetic operations after solving the linear program and finding the
bipartition.

For $h=4$ the constraint matrix of~\eqref{eq:lp}, including the
nonnegativity constraints, has $4n+3m$ rows and $3n$ columns. All its
entries belong to $\{-1,0,1\}$. By Tardos's theorem~\cite[p.~250]{Tardos1986},
the number of arithmetic operations needed to solve~\eqref{eq:lp}
is polynomial in the binary encoding length of the constraint matrix
and hence in $n$ and $m$. Each breakpoint and each midpoint is obtained from
the LP solution by a constant number of rational operations, so their
encoding lengths are polynomial in the input size as well. Thus the
algorithm is strongly polynomial.
\end{proof}

\begin{corollary}\label{cor:gap}
The integrality gap of~\eqref{eq:lp} for $h=4$, measured against
the chromatic sum, is
\[
   \sup_G\frac{\Sigma(G)}{F_4(G)}=\frac{33}{32},
\]
where $G$ ranges over all nonempty bipartite graphs.
\end{corollary}

\begin{proof}
The upper bound follows from Theorem~\ref{thm:upper}.
In $B(K_n)$ assign each copy of type $(i,j)$ half its mass to
label $i$ and half to label $j$, combining the two halves if $i=j$.
Within each bag this averages the proper colorings $a$ and $b$.
Both ends of every cross-edge are off-diagonal, so each assigns
at most $1/2$ to any label. Thus the solution is feasible and costs
$(124+132)n/2=128n$. Since $\alpha(K_n)=1$, Theorem~\ref{thm:reduction}
gives
\[
  \frac{\Sigma(B(K_n))}{F_4(B(K_n))}
  \ge \frac{132n-8}{128n}
  =\frac{33}{32}-\frac{1}{16n}.
\]
Letting $n$ tend to infinity proves the lower bound.
\end{proof}

\begin{samepage}
\section{Weighted sum coloring}\label{sec:weighted}

For positive rational vertex weights $w(v)$, let
$\cost_w(c)=\sum_{v\in V(G)} w(v)c(v)$ and let $\Sigma_w(G)$ be
its minimum over all proper colorings. In the scheduling model of
Section~\ref{sec:introduction}, this is the minimum total weighted
completion time.
\par\end{samepage}

\begin{corollary}\label{cor:weighted}
On bipartite graphs with positive rational vertex weights,
a deterministic strongly polynomial algorithm finds a proper
coloring with at most five colors and cost at most
$(33/32)\Sigma_w(G)$. For each fixed $1\le\rho<33/32$,
finding a $\rho$-approximation is \NPClass-hard.
\end{corollary}

\begin{proof}
Multiply each vertex's term in the objective of~\eqref{eq:lp} by
$w(v)$. Truncating an optimal coloring at four gives a feasible
solution for $h=4$ of cost at most $\Sigma_w(G)$. For an optimal
LP solution, multiply the inequality of Lemma~\ref{lem:round} by
$w(v)$ and sum over all vertices to obtain
\[
  \Exp[\cost_w(c)]\le \tfrac{33}{32}\sum_v w(v)
    (4-3x_{v1}-2x_{v2}-x_{v3})
    \le \tfrac{33}{32}\Sigma_w(G).
\]
The constraint matrix is unchanged, so the LP can still be solved
in strongly polynomial time. For the sweep of Theorem~\ref{thm:upper},
scale all weights by the product $D$ of their denominators. This
preserves cost comparisons. The bit length of $D$ is at most the sum
of the bit lengths of the denominators. All costs in the sweep are
integers bounded by $5\sum_v Dw(v)$, hence have polynomial bit length.
The sweep still takes $O(n\log n)$ arithmetic operations.

For hardness, keep the $16n$ weighted vertices of $\widehat B(G)$
without expanding them into copies. By Section~\ref{sec:hardness}
and Theorem~\ref{thm:reduction},
\[
  \Sigma_w(\widehat B(G))=\Sigma(B(G))=132n-8\alpha(G).
\]
Thus both bounds in the proof of Theorem~\ref{thm:hardness} carry over.
On each side of every bag, weight $2$ occurs four times and each
of the other four weights in Table~\ref{tab:types} occurs once.
\end{proof}

\section{Conclusions and open problems}\label{sec:conclusions}

In this paper we have shown that $33/32$ is the best polynomial-time
approximation ratio for minimum sum coloring of bipartite graphs,
unless $\PClass=\NPClass$. Our algorithm attains this ratio by rounding a
fractional $4$-pseudocoloring to a proper coloring with at most five
colors. With only four colors the best possible ratio is $27/26$.
Our hardness construction also establishes the exact integrality gap
of $33/32$ independently of any complexity assumption.

\begin{samepage}
The $33/32$ threshold extends to positive rational vertex
weights by Corollary~\ref{cor:weighted}. The rounding bound holds
vertex by vertex. Replacing the $88$ copies in each bag by $16$ weighted
vertices preserves both cost thresholds in Theorem~\ref{thm:hardness}.
For the parameter $q$ in that proof, the ratio of the two bounds
is still $(132-8/q)/(128+8/q)$, which tends to $33/32$ as $q$ grows.
\par\end{samepage}

Theorem~\ref{thm:hardness} also implies that for every fixed integer
$h\ge4$, finding a minimum $h$-pseudocoloring of a bipartite graph is
\NPClass-hard, since by~\eqref{eq:completion} such a pseudocoloring yields
in polynomial time an approximation ratio of
$3^h/(3^h-1)\le81/80<33/32$.

Ma{\l}afiejski et al.~\cite{Giaro2002,Malafiejski2004} find a minimum
$3$-pseudocoloring by a minimum cut. Our algorithm solves a linear
program and rounds its solution. Can a combinatorial algorithm attain
the ratio $33/32$ in time comparable to their $O(mn)$ bound?

The chromatic sum can be computed in quadratic time for bipartite graphs of maximum
degree at most four~\cite{Kosowski2009}, whereas the decision problem
is \NPClass-complete already for planar bipartite graphs of maximum degree
at most five~\cite{Giaro2002,Malafiejski2004}. The reduction in
Section~\ref{sec:hardness} uses vertices of unbounded degree.
What is the best polynomial-time approximation ratio for bipartite
graphs of maximum degree at most five?

\section*{Funding}
This research did not receive any specific grant from funding agencies
in the public, commercial, or not-for-profit sectors.

\section*{Code availability}
The supplementary program \texttt{verify\_coloring.py} checks
Lemmas~\ref{lem:local} and~\ref{lem:incompatibility} and reproduces both
tables in~\ref{app:rounding} using only the Python~3 standard library.

\section*{Declaration of generative AI use}
The authors used ChatGPT (OpenAI), including ChatGPT 6.3 Astra,
to review the literature, explore and simplify proofs, check
calculations, help draft and edit the manuscript, and prepare the
TikZ figures and verification program. The authors guided the
development of the proofs and take full responsibility for the
content of this paper.

\raggedcolsend
\phantomsection
\pdfbookmark[1]{References}{biblist}
\begingroup
\renewcommand{\bibfont}{\small}
\setlength{\bibsep}{2pt plus 0.4pt minus 0.4pt}
\bibliographystyle{elsarticle-num}
\bibliography{bipartite-sum-coloring}
\endgroup

\clearpage
\appendix
\setcounter{table}{0}
\renewcommand{\theHtable}{appendix.\Alph{section}.\arabic{table}}
\renewcommand{\thesubsection}{\Alph{section}.\arabic{subsection}}
\section{Verification of the rounding rules}\label{app:rounding}
\setlength{\abovedisplayskip}{7pt}
\setlength{\belowdisplayskip}{7pt}
\setlength{\belowdisplayshortskip}{4pt}

For each vertex $(x,y,z)$ of Figure~\ref{fig:triangle}, we compute
$S_r=(m_A+m_B)_r$ by~\eqref{eq:tails}. Averaging over sides and
rows gives $32M=\sum_r w_r S_r$ and hence
\[
  \Delta=66(4-3x-2y-z)-2\sum_r w_r S_r.
\]

\subsection{From thresholds to means}

\textbf{Rules 1 and 2.}
Rule~1 gives colors $1$ on $A$ and $2$ on $B$, so $S_1=3$.
For rule~2, the first test succeeds on $A$ when $U<4x$ and on $B$
when $U>4(1-x)$. A failure gives color $3$ on $A$ and $2$ on $B$.
Thus, clipping each endpoint to $[0,1]$,
\[
  S_2=2+2(1-\clip{4x})+\clip{4(1-x)}.
\]

\textbf{Rules 3--8.}
Let $p_r(s)$ and $q_r(s)$ be the solutions in $U$ of $t_1(U)=s$
and $t_2(U)=s$, respectively, clipped to $[0,1]$. The entries below
are the solutions \emph{before} clipping.
\[
\begin{array}{c|cc}
 r&t_1^{-1}(s)&t_2^{-1}(s)\\ \hline
 3&2s&2-2s\\
 4&s&1-2s\\
 5&s&1-s\\
 6&4s-1&3/2-2s\\
 7&2s-1&1-4s\\
 8&2s-1&1-2s
\end{array}
\]
Suppress the index $r$ on $p,q$. Since $t_1$ increases and $t_2$
decreases, missing both tests on $A$ requires
$p(x)\le U\le q(y)$. On $B$ the complementary thresholds reverse
both inequalities, giving $q(1-y)\le U\le p(1-x)$. Empty intervals
have length zero. Hence the lengths in~\eqref{eq:tails} are
\[
\begin{aligned}
 Q_1^A&=1-p(x), & Q_1^B&=p(1-x),\\
 Q_2^A&=H_A(y), & Q_2^B&=H_B(y).
\end{aligned}
\]
Here $\pos{t}=\max\{0,t\}$ and the interval lengths are
\[
 \begin{aligned}
 H_A(s)&=\pos{q(s)-p(x)},\\
 H_B(s)&=\pos{p(1-x)-q(1-s)}.
 \end{aligned}
\]
In rule~3 the last two thresholds coincide. To miss both, the
larger of $y,z$ must miss their common test, so
$Q_3^D=H_D(\max\{y,z\})$. In rules~4--8, $C_3=B$, whence
$Q_3^A=Q_2^A$ and $Q_3^B=0$. Substitution gives
\[
 \begin{aligned}
  S_r&=2+Q_1^A+Q_1^B+Q_2^A+Q_2^B\\
     &\quad +\begin{cases}
     H_A(\max\{y,z\})+2H_B(\max\{y,z\}), & r=3,\\
     Q_2^A, &4\le r\le 8.
     \end{cases}
 \end{aligned}
\]

\subsection{Checking the entries}

We can check Table~\ref{tab:vertices-eval} directly. All seventeen
vertices of Figure~\ref{fig:triangle} have coordinates in $\tfrac18\mathbb Z$.
On either side, every nonconstant threshold has intercept in
$\tfrac14\mathbb Z$ and slope of absolute value $1$, $1/2$ or $1/4$.
Thus each crossing occurs at a multiple of $1/8$.

The color is constant on each open interval between successive
eighths, so averaging over the eight midpoints gives the exact mean. Writing
$c_{r,D}(u)$ for the color in row $r$ on side $D$ at $U=u$, we get
\[
 S_r=\frac18\sum_{j=0}^7
 \bigl(c_{r,A}(u_j)+c_{r,B}(u_j)\bigr),
 \qquad u_j=\frac{2j+1}{16}.
\]

Table~\ref{tab:breakpoints} records
the endpoints of the color intervals after taking the first
successful test. A test may change without changing the assigned
color, so these lists can omit some breakpoints of Section~\ref{sec:sweep}.
Put $0$ at the start of each list and $1$ at the end.
The colors in the column heading apply to the consecutive
open intervals. The finitely many endpoints have probability zero.
A repeated endpoint gives an empty interval.

In rule~3, color $1$ occupies an initial interval on $A$ and a
final one on $B$. On $A$ both remaining thresholds decrease with
$U$. Once either test succeeds, it continues to succeed, and
color $2$ takes precedence over color $3$. Thus the remaining
colors occur in the order $4,3,2$, possibly with empty intervals.
On $B$ both thresholds increase, giving the order $2,3,5$ before
color $1$. In rules~4--8 a vertex missing
the first two tests has color $4$ on $A$ and $3$ on $B$.

The lengths assigned to colors $2$, $3$ and the remaining color
($4$ on $A$, $5$ on $B$) are $Q_1^D-Q_2^D$,
$Q_2^D-Q_3^D$ and $Q_3^D$, respectively. Adding lengths in
color order gives the following lists, where $a=1-Q_1^A$ and
$b=Q_1^B$.
\[
\setlength{\arraycolsep}{3pt}
\begin{array}{c|cc}
 r&A&B\\ \hline
 2&a&b\\
 3&a,\,a+Q_3^A,\,a+Q_2^A&b-Q_2^B,\,b-Q_3^B,\,b\\
 4\text{--}8&a,\,a+Q_2^A&b-Q_2^B,\,b
\end{array}
\]

\textbf{Rule~3 at a vertex off the grid.}
At $(1/4,3/8,3/8)$, tests $2$ and $3$ coincide, so the vertex
never receives color $3$. On $A$ the list $1/2,1,1$ gives equal
lengths for colors $1$ and $4$. On $B$ the list $3/4,3/4,1$
gives color $2$ for three quarters of the interval and $5$ for
the remainder. Thus $S_3=5/2+11/4=21/4$.

\textbf{A complete weighted sum.}
At $(1/4,1/4,1/2)$, rule~4 on $A$ gives endpoints
$1/4,1/2$ and colors $1,4,2$. On $B$ the endpoints are
$0,3/4$, so color $2$ occupies no interval. Thus
\[
 \begin{aligned}
   m_A&=1\cdot\tfrac14+4\cdot\tfrac14+2\cdot\tfrac12=\tfrac94,\\
   m_B&=2\cdot0+3\cdot\tfrac34+1\cdot\tfrac14=\tfrac52.
 \end{aligned}
\]
This gives $S_4=19/4$. The weighted sum of the eight entries is
\[
 \begin{aligned}
 32M&=3+3\cdot3+3\cdot5+\tfrac{19}4+5\\
    &\qquad+2\cdot7+3\cdot4+2\cdot5=\tfrac{291}4.
 \end{aligned}
\]
Here $4-3x-2y-z=9/4$. We obtain
$\Delta=66\cdot\tfrac94-2\cdot\tfrac{291}4=3$.

The last column of Table~\ref{tab:vertices-eval} has eleven zeros
and two occurrences each of $1,2,3$. Thus all seventeen inequalities hold.
The accompanying program \texttt{verify\_coloring.py} checks both
tables using exact rational arithmetic. For all $272$ side means
it compares integration between threshold crossings with the tail
formula~\eqref{eq:tails} and the average over the eight midpoints.

\begin{table*}[p]
\centering
\caption{Rule sums $S_r$, weighted total $32M$ and scaled slack
$\Delta=66(4-3x-2y-z)-2\sum_r w_r S_r$. The final two vertices lie
off the quarter grid.}\label{tab:vertices-eval}
\small\renewcommand{\arraystretch}{0.9}
\setlength{\tabcolsep}{3pt}
\begin{tabular*}{\linewidth}{@{\extracolsep{\fill}}l*{10}{c}@{}}
\toprule
$(x,y,z)$ & $S_1$ & $S_2$ & $S_3$ & $S_4$ & $S_5$ & $S_6$ & $S_7$ & $S_8$ & $32M$ & $\Delta$ \\
Weight $w_r$ & $1$ & $3$ & $3$ & $1$ & $1$ & $2$ & $3$ & $2$ & & \\
\midrule
$(0,0,1)$ & $3$ & $5$ & $6$ & $7$ & $7$ & $7$ & $7$ & $7$ & $99$ & $0$ \\
$(0,1/4,3/4)$ & $3$ & $5$ & $6$ & $6$ & $25/4$ & $7$ & $5$ & $6$ & $357/4$ & $3$ \\
$(0,1/2,1/2)$ & $3$ & $5$ & $6$ & $5$ & $11/2$ & $11/2$ & $5$ & $5$ & $165/2$ & $0$ \\
$(0,3/4,1/4)$ & $3$ & $5$ & $5$ & $9/2$ & $19/4$ & $4$ & $5$ & $9/2$ & $297/4$ & $0$ \\
$(0,1,0)$ & $3$ & $5$ & $4$ & $4$ & $4$ & $4$ & $4$ & $4$ & $66$ & $0$ \\
\addlinespace[3pt]
$(1/4,0,3/4)$ & $3$ & $3$ & $5$ & $23/4$ & $23/4$ & $7$ & $6$ & $6$ & $165/2$ & $0$ \\
$(1/4,1/4,1/2)$ & $3$ & $3$ & $5$ & $19/4$ & $5$ & $7$ & $4$ & $5$ & $291/4$ & $3$ \\
$(1/4,1/2,1/4)$ & $3$ & $3$ & $9/2$ & $17/4$ & $17/4$ & $11/2$ & $4$ & $4$ & $65$ & $2$ \\
$(1/4,3/4,0)$ & $3$ & $3$ & $7/2$ & $15/4$ & $7/2$ & $4$ & $4$ & $7/2$ & $227/4$ & $2$ \\
\addlinespace[3pt]
$(1/2,0,1/2)$ & $3$ & $3$ & $4$ & $9/2$ & $9/2$ & $4$ & $5$ & $5$ & $66$ & $0$ \\
$(1/2,1/4,1/4)$ & $3$ & $3$ & $9/2$ & $7/2$ & $15/4$ & $4$ & $3$ & $4$ & $231/4$ & $0$ \\
$(1/2,1/2,0)$ & $3$ & $3$ & $3$ & $7/2$ & $3$ & $7/2$ & $3$ & $3$ & $99/2$ & $0$ \\
\addlinespace[3pt]
$(3/4,0,1/4)$ & $3$ & $3$ & $3$ & $13/4$ & $13/4$ & $2$ & $7/2$ & $7/2$ & $49$ & $1$ \\
$(3/4,1/4,0)$ & $3$ & $3$ & $5/2$ & $11/4$ & $5/2$ & $2$ & $5/2$ & $5/2$ & $165/4$ & $0$ \\
\addlinespace[3pt]
$(1,0,0)$ & $3$ & $2$ & $2$ & $2$ & $2$ & $2$ & $2$ & $2$ & $33$ & $0$ \\
\midrule
$(1/4,3/8,3/8)$ & $3$ & $3$ & $21/4$ & $17/4$ & $37/8$ & $25/4$ & $4$ & $9/2$ & $561/8$ & $0$ \\
$(3/4,1/8,1/8)$ & $3$ & $3$ & $13/4$ & $11/4$ & $23/8$ & $2$ & $5/2$ & $3$ & $359/8$ & $1$ \\
\bottomrule
\end{tabular*}
\par\medskip
\centering
\caption{Endpoints of the color intervals as $U$ increases.
Side $A$ appears above $B$. Rule~1 is constant.
The side means $M_D=\sum_r w_r(m_D)_r/16$ satisfy $M_A+M_B=2M$.}
\label{tab:breakpoints}
\small\renewcommand{\arraystretch}{0.81}
\setlength{\tabcolsep}{2pt}
\newcommand{\roundpair}[2]{%
  \raisebox{0pt}[\dimexpr\height+1.25pt\relax][\dimexpr\depth+1.25pt\relax]{%
    $\begin{array}{@{}c@{}}#1\\#2\end{array}$}}
\begin{tabular*}{\linewidth}{@{\extracolsep{\fill}}l*{9}{c}@{}}
\toprule
$(x,y,z)$ & Rule 2 & Rule 3 & Rule 4 & Rule 5 & Rule 6 & Rule 7 & Rule 8 & \roundpair{M_A}{M_B} & $2M$ \\
\roundpair{A}{B} &
\roundpair{1|3}{2|1} & \roundpair{1|4|3|2}{2|3|5|1} &
\roundpair{1|4|2}{2|3|1} & \roundpair{1|4|2}{2|3|1} &
\roundpair{1|4|2}{2|3|1} & \roundpair{1|4|2}{2|3|1} &
\roundpair{1|4|2}{2|3|1} & & \\
\midrule
$(0,0,1)$ & \roundpair{0}{1} & \roundpair{0,0,1}{0,1,1} & \roundpair{0,1}{0,1} & \roundpair{0,1}{0,1} & \roundpair{0,1}{0,1} & \roundpair{0,1}{0,1} & \roundpair{0,1}{0,1} & \roundpair{55/16}{11/4} & $99/16$ \\
$(0,1/4,3/4)$ & \roundpair{0}{1} & \roundpair{0,1/2,1}{1/2,1,1} & \roundpair{0,1/2}{0,1} & \roundpair{0,3/4}{1/4,1} & \roundpair{0,1}{0,1} & \roundpair{0,0}{0,1} & \roundpair{0,1/2}{0,1} & \roundpair{47/16}{169/64} & $357/64$ \\
$(0,1/2,1/2)$ & \roundpair{0}{1} & \roundpair{0,1,1}{1,1,1} & \roundpair{0,0}{0,1} & \roundpair{0,1/2}{1/2,1} & \roundpair{0,1/2}{1/2,1} & \roundpair{0,0}{0,1} & \roundpair{0,0}{0,1} & \roundpair{43/16}{79/32} & $165/32$ \\
$(0,3/4,1/4)$ & \roundpair{0}{1} & \roundpair{0,1/2,1/2}{1,1,1} & \roundpair{0,0}{1/2,1} & \roundpair{0,1/4}{3/4,1} & \roundpair{0,0}{1,1} & \roundpair{0,0}{0,1} & \roundpair{0,0}{1/2,1} & \roundpair{75/32}{147/64} & $297/64$ \\
$(0,1,0)$ & \roundpair{0}{1} & \roundpair{0,0,0}{1,1,1} & \roundpair{0,0}{1,1} & \roundpair{0,0}{1,1} & \roundpair{0,0}{1,1} & \roundpair{0,0}{1,1} & \roundpair{0,0}{1,1} & \roundpair{17/8}{2} & $33/8$ \\
\addlinespace[3pt]
$(1/4,0,3/4)$ & \roundpair{1}{1} & \roundpair{1/2,1/2,1}{0,1,1} & \roundpair{1/4,1}{0,3/4} & \roundpair{1/4,1}{0,3/4} & \roundpair{0,1}{0,1} & \roundpair{0,1}{0,1/2} & \roundpair{0,1}{0,1/2} & \roundpair{89/32}{19/8} & $165/32$ \\
$(1/4,1/4,1/2)$ & \roundpair{1}{1} & \roundpair{1/2,1,1}{1/2,1,1} & \roundpair{1/4,1/2}{0,3/4} & \roundpair{1/4,3/4}{1/4,3/4} & \roundpair{0,1}{0,1} & \roundpair{0,0}{0,1/2} & \roundpair{0,1/2}{0,1/2} & \roundpair{73/32}{145/64} & $291/64$ \\
$(1/4,1/2,1/4)$ & \roundpair{1}{1} & \roundpair{1/2,1,1}{1,1,1} & \roundpair{1/4,1/4}{0,3/4} & \roundpair{1/4,1/2}{1/2,3/4} & \roundpair{0,1/2}{1/2,1} & \roundpair{0,0}{0,1/2} & \roundpair{0,0}{0,1/2} & \roundpair{63/32}{67/32} & $65/16$ \\
$(1/4,3/4,0)$ & \roundpair{1}{1} & \roundpair{1/2,1/2,1/2}{1,1,1} & \roundpair{1/4,1/4}{1/2,3/4} & \roundpair{1/4,1/4}{3/4,3/4} & \roundpair{0,0}{1,1} & \roundpair{0,0}{0,1/2} & \roundpair{0,0}{1/2,1/2} & \roundpair{13/8}{123/64} & $227/64$ \\
\addlinespace[3pt]
$(1/2,0,1/2)$ & \roundpair{1}{1} & \roundpair{1,1,1}{0,1,1} & \roundpair{1/2,1}{0,1/2} & \roundpair{1/2,1}{0,1/2} & \roundpair{1,1}{0,1} & \roundpair{0,1}{0,0} & \roundpair{0,1}{0,0} & \roundpair{17/8}{2} & $33/8$ \\
$(1/2,1/4,1/4)$ & \roundpair{1}{1} & \roundpair{1,1,1}{1/2,1/2,1} & \roundpair{1/2,1/2}{0,1/2} & \roundpair{1/2,3/4}{1/4,1/2} & \roundpair{1,1}{0,1} & \roundpair{0,0}{0,0} & \roundpair{0,1/2}{0,0} & \roundpair{49/32}{133/64} & $231/64$ \\
$(1/2,1/2,0)$ & \roundpair{1}{1} & \roundpair{1,1,1}{1,1,1} & \roundpair{1/2,1/2}{0,1/2} & \roundpair{1/2,1/2}{1/2,1/2} & \roundpair{1,1}{1/2,1} & \roundpair{0,0}{0,0} & \roundpair{0,0}{0,0} & \roundpair{11/8}{55/32} & $99/32$ \\
\addlinespace[3pt]
$(3/4,0,1/4)$ & \roundpair{1}{1} & \roundpair{1,1,1}{0,1/2,1/2} & \roundpair{3/4,1}{0,1/4} & \roundpair{3/4,1}{0,1/4} & \roundpair{1,1}{0,0} & \roundpair{1/2,1}{0,0} & \roundpair{1/2,1}{0,0} & \roundpair{25/16}{3/2} & $49/16$ \\
$(3/4,1/4,0)$ & \roundpair{1}{1} & \roundpair{1,1,1}{1/2,1/2,1/2} & \roundpair{3/4,3/4}{0,1/4} & \roundpair{3/4,3/4}{1/4,1/4} & \roundpair{1,1}{0,0} & \roundpair{1/2,1/2}{0,0} & \roundpair{1/2,1/2}{0,0} & \roundpair{19/16}{89/64} & $165/64$ \\
\addlinespace[3pt]
$(1,0,0)$ & \roundpair{1}{0} & \roundpair{1,1,1}{0,0,0} & \roundpair{1,1}{0,0} & \roundpair{1,1}{0,0} & \roundpair{1,1}{0,0} & \roundpair{1,1}{0,0} & \roundpair{1,1}{0,0} & \roundpair{1}{17/16} & $33/16$ \\
\midrule
$(1/4,3/8,3/8)$ & \roundpair{1}{1} & \roundpair{1/2,1,1}{3/4,3/4,1} & \roundpair{1/4,1/4}{0,3/4} & \roundpair{1/4,5/8}{3/8,3/4} & \roundpair{0,3/4}{1/4,1} & \roundpair{0,0}{0,1/2} & \roundpair{0,1/4}{0,1/2} & \roundpair{135/64}{291/128} & $561/128$ \\
$(3/4,1/8,1/8)$ & \roundpair{1}{1} & \roundpair{1,1,1}{1/4,1/4,1/2} & \roundpair{3/4,3/4}{0,1/4} & \roundpair{3/4,7/8}{1/8,1/4} & \roundpair{1,1}{0,0} & \roundpair{1/2,1/2}{0,0} & \roundpair{1/2,3/4}{0,0} & \roundpair{81/64}{197/128} & $359/128$ \\
\bottomrule
\end{tabular*}
\end{table*}

\end{document}